%% file: main.tex
\documentclass[letterpaper,journal,10pt]{IEEEtran}
\usepackage{amsmath,amssymb}
\usepackage{amsthm}
\usepackage{graphicx}
\usepackage{tikz}
\usepackage{url}
\usepackage{cite}
\graphicspath{{figures/}}

\begin{document}
\bstctlcite{IEEEreferencecontrol}
\title{Non-Stationary Near-Field Channel Modeling for Electromagnetic Information Theory: A Dynamic-Range-Aware Perspective}
\author{Zhenyun~Hu, Heng~Wang,~\IEEEmembership{Member,~IEEE,}
Jianhua~Zhang,~\IEEEmembership{Fellow,~IEEE,}\\
Lei~Tian,~\IEEEmembership{Member,~IEEE,} and Boyuan~Zeng%
\thanks{The authors are with the State Key Laboratory of Networking and Switching Technology,
Beijing University of Posts and Telecommunications, Beijing 100876, China.
Their e-mail addresses are huzhenyun@bupt.edu.cn,
hengwang@bupt.edu.cn, jhzhang@bupt.edu.cn,
tianlbupt@bupt.edu.cn, and 2020210567@bupt.cn, respectively.}}
\pagestyle{plain}
\maketitle
\thispagestyle{plain}
\raggedbottom

\begin{abstract}
Electromagnetic information theory (EIT) provides a physically consistent framework for near-field channel analysis. Although various near-field channel models for EIT have been developed, most are formulated under the assumption of a fixed scattering region, which limits their ability to characterize channel evolution in mobile scenarios.
To address this limitation, we propose a non-stationary near-field channel model for EIT in mobile scenarios by introducing a position-dependent effective scattering region. Specifically, the field over the scattering environment is decomposed into a deterministic incident field and a random scattering response, thereby accounting for the spatially nonuniform excitation induced by near-field propagation.
The local power contribution is then evaluated, and a normalized dynamic-range threshold is applied to determine the effective scattering region for each transceiver configuration. The resulting time-varying effective scattering region is further incorporated into the channel correlation formulation, leading to an analytical expression for the spatio-temporal correlation function. Ray-tracing results show that the proposed model captures the evolution of spatial and temporal channel correlations induced by transmitter mobility.

\end{abstract}


\section{Introduction}
\label{sec:introduction}

\IEEEPARstart{T}{o} satisfy the demands of 6G wireless systems~\cite{zhang2026weit}, candidate technologies such as continuous-aperture multiple-input multiple-output (MIMO), extremely large-scale MIMO (XL-MIMO), and reconfigurable intelligent surfaces have garnered extensive attention. These technologies offer enhanced capabilities for manipulating electromagnetic (EM) fields, thereby enabling higher array gains and additional spatial degrees of freedom \cite{zhu2022foundations,wei2024hmimo,ge2023systematic,lu2025risdesign}.
Furthermore, owing to their enlarged apertures and high operating frequencies, these technologies commonly operate in the radiative near-field region. Unlike far-field propagation, near-field propagation exhibits spherical wavefronts, spatially varying amplitudes, and location-dependent visibility, providing additional opportunities to exploit spatial degrees of freedom.
Accurate near-field channel modeling is therefore needed to characterize these propagation effects \cite{miao2025farnear,zhang2026unified}. 
Conventional geometry-based stochastic models (GBSMs) approximate the electromagnetic propagation environment with a finite number of discrete paths and scatterers. 
Although widely used for system-level simulations, these models commonly represent propagation paths in scatterers as point sources, which may limit their accuracy in continuous near-field environments. Moreover, they require extensive measurement data and empirically fitted parameters \cite{renzo2024esit,wan2023mutual,zhang2026weit,wang2025dtc}.
To exploit the spatial degrees of freedom offered by near-field communications, channel models for electromagnetic information theory (EIT) have been developed to characterize near-field propagation through continuous electromagnetic fields governed by Maxwell's equations \cite{pizzo2019dof,pizzo2021fourier,yuan2021edof,zhang2021capmimo}.

Channel modeling for EIT can be broadly categorized into deterministic and stochastic approaches \cite{zhu2022foundations,zhu2024capacity}.
In \cite{pizzo2020stationary,pizzo2022spatial}, spatially stationary electromagnetic random channels are modeled as Gaussian random fields using Fourier plane-wave spectral representations consistent with the Helmholtz equation. 
Then, a closed-form spatio-temporal correlation function for spatially stationary channels was developed by averaging plane-wave solutions over an angular distribution \cite{zhu2025eitstatistical}.
In a near-field environment, the propagation geometry and electromagnetic interaction between the array and the scattering region vary with spatial position. 
Consequently, different array elements observe different scattered field responses, leading to spatial non-stationarity in the channel statistics \cite{jost2012scatterers,xu2025empirical,huang2023v2v}.
In \cite{wan2024nearfield,wan2024isit}, a spatially non-stationary near-field channel model for EIT was proposed using electromagnetic scattering theory. 
In this model, the spatial correlation function is expressed as an integral over the scattering region, accounting for electromagnetic propagation through Green’s functions and the properties of the scattering medium.
However, this model is developed for static scenarios and therefore cannot adequately characterize the mobility-induced evolution of the effective scattering region and the resulting channel statistics.

\begin{figure}[!t]
\centering
\includegraphics[width=0.78\linewidth]{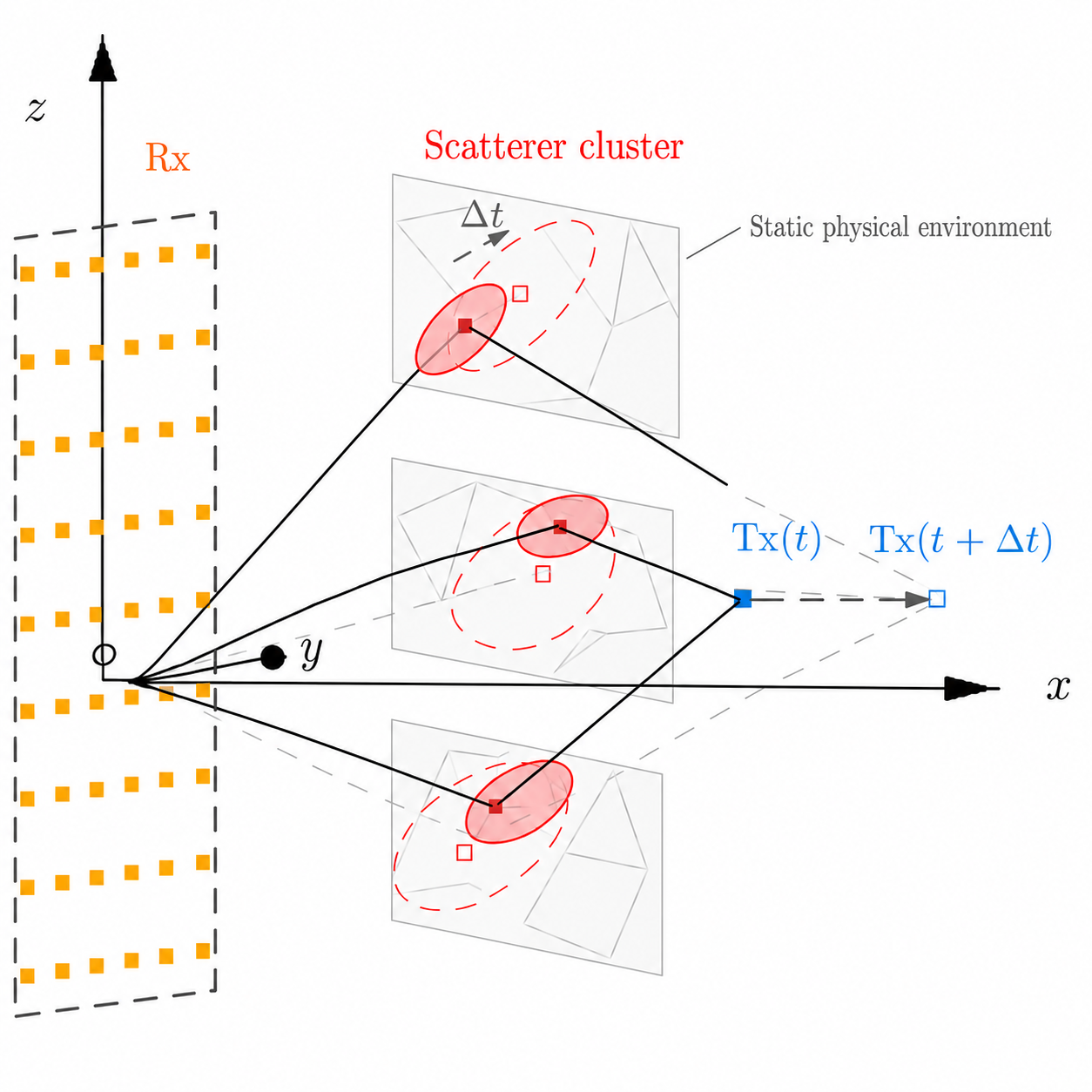}
\caption{Three-dimensional near-field statistical channel model used as the physical reference geometry.}
\label{fig:nearfield_model}
\end{figure}

Fig.~\ref{fig:nearfield_model} illustrates a typical mobile near-field communication scenario. Gray objects represent physical entities, and the red regions indicate the scattering regions associated with the Tx positions at $t$ and $t+\Delta t$. As the Tx moves, variations in propagation distance and incident-field distribution cause the dominant scattering region to shift and change in spatial extent \cite{xu2025empirical,miao2025farnear}. Existing near-field channel models for EIT typically assume a fixed scattering region and therefore cannot characterize this mobility-induced evolution. Moreover, these models generally assume spatially uniform average electric-field power over the scattering region, neglecting the variation in propagation loss from the Tx to different scattering locations.

To address these limitations, this paper develops a non-stationary near-field channel model for EIT that accounts for the position-dependent evolution of the effective scattering region. The electric field at each scattering location is represented as the product of a deterministic incident field, which captures propagation loss from the Tx, and a random field describing the scattering medium. The local power contribution of each scattering location is characterized by the Tx-to-scatterer and scatterer-to-Rx propagation losses together with the material contrast. A normalized dynamic-range threshold identifies the effective scattering region for each Tx position. For a homogeneous scattering environment, the boundary of this region is further characterized analytically. The main contributions of this work are summarized as follows.

\begin{itemize}
\item We decompose the electric field at each scattering location into a deterministic incident field and a random scattering response. This decomposition explicitly accounts for variation in propagation loss across scattering locations, thereby characterizing the spatially nonuniform field distribution induced by near-field propagation.

\item We analytically derive the spatial distribution of the local power contribution and introduce a normalized dynamic-range threshold to determine the position-dependent effective scattering region, thereby characterizing its mobility-induced evolution as the Tx moves.

\item We incorporate the time-varying effective scattering region into a spatio-temporal electromagnetic correlation function and validate the resulting model against Sionna ray-tracing (RT) data. Numerical results show that the proposed model captures the main evolution of both spatial and temporal channel correlations under transmitter mobility.
\end{itemize}

The remainder of this paper is organized as follows. Section~II establishes the MIMO signal model and its electromagnetic field representation. Section~III develops the corrected field statistics, the effective scattering region, and the non-stationary spatio-temporal correlation function. Section~IV presents the RT configuration and numerical validation. Section~V concludes the paper.

\section{EM Channel Model for a MIMO System}
\label{sec:em_foundation}

Consider a MIMO system with \(N\) transmit antennas and
\(M\) receive antennas, as shown in Fig.~\ref{fig:nearfield_model}. The received signal is expressed as
\begin{equation}
\mathbf{y}(t) = \mathbf{H}(t)\mathbf{x}(t) + \mathbf{n}(t),
\label{eq:baseband}
\end{equation}
where
\(\mathbf{x}(t)\in\mathbb{C}^{N\times 1}\) and
\(\mathbf{y}(t)\in\mathbb{C}^{M\times 1}\) are the
transmitted and received signal vectors, respectively, \(\mathbf{n}(t)\) is additive white Gaussian noise, and \(\mathbf{H}(t)=\{h_{m,n}\}\in\mathbb{C}^{M\times N}\) is the time-varying channel matrix. 
Conventional channel models represent propagation through discrete paths in scatterers, which can have difficulty characterizing continuous near-field field variations.
From the EIT perspective, however, each \(h_{m,n}(t)\) is associated with the electromagnetic field response at the \(m\)-th receive antenna generated by the excitation of the \(n\)-th transmit antenna. 
Accordingly, characterizing \(\mathbf{H}(t)\) requires determining the electromagnetic field generated by each transmit antenna at the receive antenna locations in the presence of the surrounding scattering environment.
For a given channel snapshot, the scalar expression for the total electric field $E(\mathbf r)$ at the receive location satisfies \cite{wan2024nearfield}
\begin{equation}
\begin{aligned}
E(\mathbf{r})
&= j\omega\mu_0
\int_{V_s}G(\mathbf{r},\mathbf{r}')J(\mathbf{r}')\,d\mathbf{r}'\\
&\quad
+ \int_V G(\mathbf{r},\mathbf{r}')
\bigl(k^2(\mathbf{r}')-k_0^2\bigr)
E(\mathbf{r}')\,d\mathbf{r}' ,
\end{aligned}
\label{eq:source_destination}
\end{equation}
where \(\mathbf{r}\) denotes the receive location and \(\mathbf{r}'\) is the integration position. 
The region $V_s$ denotes the Tx source region hosting the current density $J(\mathbf r')$, and \(V\) denotes the physical scattering region represented by the gray objects in Fig.~\ref{fig:nearfield_model}.
\( G(\mathbf{r},\mathbf{r}')=\frac{e^{-jk_0\|\mathbf{r}-\mathbf{r}'\|}}{4\pi\|\mathbf{r}-\mathbf{r}'\|} \)
is the free-space scalar Green's function. Here, $j=\sqrt{-1}$, $\omega$ is the angular frequency, and $\mu_0$ and $\epsilon_0$ are the free-space permeability and permittivity. Thus, $k_0=\omega\sqrt{\mu_0\epsilon_0}$ is the free-space wavenumber. The local wavenumber is $k(\mathbf r)=\omega\sqrt{\mu(\mathbf r)\epsilon(\mathbf r)}$, where $\mu(\mathbf r)$ and $\epsilon(\mathbf r)$ are the material permeability and permittivity. $E(\mathbf r')$ denotes the electric field at the scattering location $\mathbf r'$ within $V$.

The first term in \eqref{eq:source_destination} represents the deterministic line-of-sight (LoS) component, which can be directly evaluated from the propagation geometry between the Tx and Rx. The second term is the non-line-of-sight (NLoS) scattered field, which depends on the complex scattering environment and is typically characterized statistically \cite{deepnis2019,chew1995,chen2018}. Existing statistical near-field models rely on simplifying assumptions that limit accuracy in mobile scenarios. Accordingly, this work aims to provide a more accurate statistical characterization of the NLoS scattered field in mobile near-field scenarios.
By omitting the deterministic LoS term in \eqref{eq:source_destination}, we first consider the instantaneous spatial correlation of the NLoS scattered field at a given time $t$, defined as
\begin{equation}
R_E(\mathbf r_1,\mathbf r_2;t)=\mathbb E\left[E_s(\mathbf r_1,t)E_s^*(\mathbf r_2,t)\right].
\end{equation}
Since the following derivation focuses on the spatial statistics within a channel snapshot, the time index $t$ is omitted for notational simplicity. The spatial correlation can then be expressed as
\begin{equation}
\begin{split}
R_E(\mathbf{r}_1,\mathbf{r}_2)
&= \mathbb{E}\Bigg[
\int_V\int_V  G(\mathbf{r}_1,\mathbf{r}'_1)G^*(\mathbf{r}_2,\mathbf{r}'_2)
\bigl(k^2(\mathbf{r}'_1)-k_0^2\bigr) \\
&\qquad \times
\bigl(k^2(\mathbf{r}'_2)-k_0^2\bigr)
E(\mathbf{r}'_1)E^*(\mathbf{r}'_2)
\,d\mathbf{r}'_1\,d\mathbf{r}'_2
\Bigg].
\end{split}
\label{eq:general_spatial_corr}
\end{equation}

In \cite{wan2024nearfield}, for analytical convenience, the correlation of the electric field $E(\mathbf{r}')$ within the scattering region is modeled as spatially white assumption, meaning that fields at distinct scattering locations are uncorrelated.
For two positions $\mathbf{r}'_1$ and $\mathbf{r}'_2$ in the scattering region, this assumption can be written as:
\begin{equation}
\mathbb{E}\!\left[E(\mathbf{r}'_1)E^*(\mathbf{r}'_2)\right]
= \beta\,\delta(\mathbf{r}'_1-\mathbf{r}'_2).
\label{eq:white_total_field}
\end{equation}
Substituting \eqref{eq:white_total_field} into \eqref{eq:general_spatial_corr}, the spatial correlation function reduces to
\begin{equation}
R(\mathbf{r}_1,\mathbf{r}_2)
= \beta\int_V
G(\mathbf{r}_1,\mathbf{r}')G^*(\mathbf{r}_2,\mathbf{r}')
\bigl(k^2(\mathbf{r}')-k_0^2\bigr)^2\,d\mathbf{r}'.
\label{eq:wan_nf_static_corr}
\end{equation}
The term $\bigl(k^2(\mathbf{r}')-k_0^2\bigr)^2$ is interpreted as the gain of electromagnetic waves from the scatterer region $V$ \cite{wan2024nearfield}:
\begin{equation}
f(\mathbf{r}')=\bigl(k^2(\mathbf{r}')-k_0^2\bigr)^2.
\label{eq:material_gain}
\end{equation}
Here, $\beta$ is the variance scaling of the random field, and $\delta(\mathbf r'_1-\mathbf r'_2)$ is the Dirac delta distribution, which is zero for distinct locations and represents spatially uncorrelated scattering. 
$f(\mathbf r')$ characterizes the material properties of the scattering region. Depending on the scattering model, it may be uniform over a surface \cite{Christou2017FarField}, ring-like \cite{Mittal2009Angle}, or point-like \cite{Lu2023NearField}.

\section{Proposed EM Channel Model}
\label{sec:spacetime_kernel}
The EM channel model above has two shortcomings. First, it applies a spatially white field assumption directly to the electric field at the scattering locations. This approximation is plausible when the Tx and Rx are far from the scatterer so that the incident field is approximately a uniform plane wave, or when the scattering cluster is small relative to the propagation distance \cite{11316669}. For large continuous scatterers in the near field, however, the propagation distance from the Tx varies considerably across the scattering region, resulting in spatially varying incident-field power. This contradicts the uniform-power assumption implied by \eqref{eq:white_total_field}. Furthermore, \eqref{eq:wan_nf_static_corr} assumes a fixed integration region for the scatterers. This approximation may be reasonable for a stationary Tx but becomes inadequate when the Tx moves. As illustrated by the red regions in Fig.~\ref{fig:nearfield_model}, both the location and spatial extent of the scattering region vary with the Tx position \cite{jost2012scatterers,xu2025empirical,huang2023v2v}. Consequently, a model with a fixed scattering region cannot adequately characterize the mobility-induced evolution of the channel statistics.

\subsection{Corrected Spatial White Assumption}
\label{subsec:decoupling and general_spacetime}

To account for the nonuniform incident field within the scattering region, the electric field at each scattering location is decomposed into a deterministic incident field and a random scattering response:
\begin{equation}
E(\mathbf{r}')
=
E_{\mathrm{inc}}(\mathbf{r}')
\psi(\mathbf{r}').
\label{eq:field_decoupling}
\end{equation}
The deterministic incident field \(E_{\mathrm{inc}}(\mathbf{r}')\) represents the field arriving at the scattering location \(\mathbf{r}'\) from the Tx position \(\mathbf{r}_{\mathrm{tx}}\).
For an isotropic antenna, $E_{\mathrm{inc}}(\mathbf{r}')=\sqrt{P_{tx}}\,G(\mathbf{r}',\mathbf{r}_{tx})$.
Due to the different Tx-to-scatterer propagation distances, $E_{\mathrm{inc}}(\mathbf r')$ varies spatially over the scattering region and captures the nonuniform incident-field distribution caused by propagation loss. The complex random coefficient $\psi(\mathbf{r}')$ characterizes random amplitude attenuation and phase perturbation associated with the scattering properties of the medium \cite{bjornson2020power,basar2019ris}. Equation \eqref{eq:white_total_field} applies spatially white assumption to the correlation of the electric field $E(\mathbf r')$ at the scattering locations, whereas the decomposition in \eqref{eq:field_decoupling} applies it only to the random scattering coefficient $\psi(\mathbf r')$, leaving the deterministic incident field spatially nonuniform.
Accordingly, the random scattering response is modeled as
\begin{equation}
\mathbb{E}\!\left[
\psi(\mathbf{r}'_1)\psi^*(\mathbf{r}'_2)
\right]
=
\beta\,\delta(\mathbf{r}'_1-\mathbf{r}'_2).
\label{eq:white_micro_response}
\end{equation}
Combining \eqref{eq:field_decoupling} and \eqref{eq:white_micro_response}, we obtain the autocorrelation of the electric field as
\begin{equation}
\begin{aligned}
\mathbb{E}\!\left[
E(\mathbf r'_1) E^*(\mathbf r'_2)
\right] 
&=
E_{\mathrm{inc}}(\mathbf r'_1)
E_{\mathrm{inc}}^*(\mathbf r'_2) \times\mathbb{E}\!\left[
\psi(\mathbf r'_1)\psi^*(\mathbf r'_2)
\right] \\
&=
P_{\mathrm{tx}}
G(\mathbf r'_1,\mathbf r_{\mathrm{tx}})
G^*(\mathbf r'_2,\mathbf r_{\mathrm{tx}}) \times \beta\delta(\mathbf r'_1-\mathbf r'_2).
\label{eq:nonstationary_total_field}
\end{aligned}
\end{equation}
By substituting \eqref{eq:nonstationary_total_field} into \eqref{eq:general_spatial_corr}, the spatial correlation function can be written as
\begin{equation}
\begin{aligned}
R(\mathbf{r}_1,\mathbf{r}_2) & = P_{\mathrm{tx}}\beta\int_V
G(\mathbf{r}_1,\mathbf{r}')G^*(\mathbf{r}_2,\mathbf{r}')  \\
& \times |G(\mathbf r',\mathbf r_{\mathrm{tx}})|^2
\bigl(k^2(\mathbf{r}')-k_0^2\bigr)^2\,d\mathbf{r}'.
\label{eq:me_nf_static_corr}
\end{aligned}
\end{equation}
Equation \eqref{eq:me_nf_static_corr} shows that the spatial correlation function is affected by the Tx-to-scatterer propagation gain \(\left|G(\mathbf{r}',\mathbf{r}_{\mathrm{tx}})\right|^2\).
For a given Tx-Rx configuration, different scattering locations make unequal contributions to the spatial correlation because their power contributions differ. This observation provides a basis for identifying significant scattering locations and defining a position-dependent effective scattering region instead of a fixed integration region, thereby addressing the second limitation of the existing model.

\subsection{Effective Scattering Region}

To characterize how the scattering integration region varies as the Tx moves, we identify the scattering locations that make significant contributions to the NLoS received power. These locations form a position-dependent set, denoted by $\mathcal{S}_{\mathrm{eff}}$, which we define as the effective scattering region. Scattering locations with negligible contributions are excluded. To quantify each location's contribution, we consider the average NLoS received power at $\mathbf r_{\mathrm{rx}}$, obtained from the spatial correlation function as $P(\mathbf r_{\mathrm{rx}})=R(\mathbf r_{\mathrm{rx}},\mathbf r_{\mathrm{rx}})$, which yields
\begin{equation}
\begin{aligned}
P(\mathbf{r}_{rx}) & = P_{\mathrm{tx}}\beta\int_V
|G(\mathbf r',\mathbf r_{\mathrm{rx}})|^2 \\
& \times |G(\mathbf r',\mathbf r_{\mathrm{tx}})|^2
\bigl(k^2(\mathbf{r}')-k_0^2\bigr)^2\,d\mathbf{r}'.
\label{eq:wan_nf_static_power}
\end{aligned}
\end{equation}
For free space propagation, the Green's function is $G(\mathbf r',\mathbf r_{\mathrm{rx}}) = \frac{ \exp\!\left(-jk_0\left\|\mathbf r'-\mathbf r_{\mathrm{rx}}\right\|\right)}{4\pi\left\|\mathbf r'-\mathbf r_{\mathrm{rx}}\right\|}$. Substituting this expression into \eqref{eq:wan_nf_static_power}, the received power can be expressed as $P(\mathbf r_{\mathrm{rx}})=\int_VI(\mathbf r';\mathbf r_{\mathrm{tx}},\mathbf r_{\mathrm{rx}})\,d\mathbf r'$, where the local power contribution density is given by
\begin{equation}
I(\mathbf r';\mathbf r_{\mathrm{tx}},\mathbf r_{\mathrm{rx}})=
\frac{P_{\mathrm{tx}}\beta}{(4\pi)^4}
\frac{
\bigl(k^2(\mathbf r')-k_0^2\bigr)^2
}{
\left|\mathbf r'-\mathbf r_{\mathrm{tx}}\right|^2
\left|\mathbf r_{\mathrm{rx}}-\mathbf r'\right|^2
}.
\label{eq:full_SPCD}
\end{equation}
The local power contribution density \(I(\mathbf{r}';\mathbf{r}_{\mathrm{tx}},\mathbf{r}_{\mathrm{rx}})\) provides a basis for determining the location of the dominant scattering contribution, because its maximum corresponds to the scattering location with the largest contribution to the received power. 
The following two subsections use this maximum and introduce a dynamic range threshold to determine, respectively, the position and extent of the effective scattering region.

\subsubsection{Location Variation of the Effective  Scattering Region}
\label{subsec:center_drag}

Let $\Omega$ denote the fixed physical environment in which scattering may occur. The location with the largest contribution to the NLoS received power is defined as
\begin{equation}
\begin{aligned}
\mathbf r_{\mathrm{peak}}
&=
\underset{\mathbf r'\in\Omega}{\arg\max}
I\left(\mathbf r';\mathbf r_{\mathrm{tx}},\mathbf r_{\mathrm{rx}}\right)\ \\
&=
\underset{\mathbf r'\in\Omega}{\arg\max}
\frac{\bigl(k^2(\mathbf{r}') - k_0^2\bigr)^2}
{\left|\mathbf r'-\mathbf r_{\mathrm{tx}}\right|^2
\left|\mathbf r_{\mathrm{rx}}-\mathbf r'\right|^2}.
\end{aligned}
\label{eq:maximum_contribution_location}
\end{equation}
The terms independent of \(\mathbf r'\) are omitted because they do not affect the maximizing location. To focus on the effect of propagation loss, 
we consider a homogeneous scattering environment with \(f(\mathbf r')=f_0\). In this case, \eqref{eq:maximum_contribution_location} reduces to
\begin{equation}
\mathbf r_{\mathrm{peak}} = \underset{\mathbf r'\in\Omega}{\arg\min}
\left|\mathbf r'-\mathbf r_{\mathrm{tx}}\right|^2
\left|\mathbf r_{\mathrm{rx}}-\mathbf r'\right|^2.
\label{eq:maximum_contribution_uniform}
\end{equation}
Equation~\eqref{eq:maximum_contribution_uniform} shows that the dominant scattering location is determined by the combined Tx-to-scatterer and scatterer-to-Rx propagation distances. As the Tx moves, these distances vary across $\Omega$, causing $\mathbf r_{\mathrm{peak}}$ to change. Hence, the location of the dominant scattering contribution is position dependent.

\subsubsection{Size Variation of the Effective Scattering Region}
\label{subsec:cassini_region}

\begin{figure}[!t]
\centering
\includegraphics[width=0.8\linewidth]{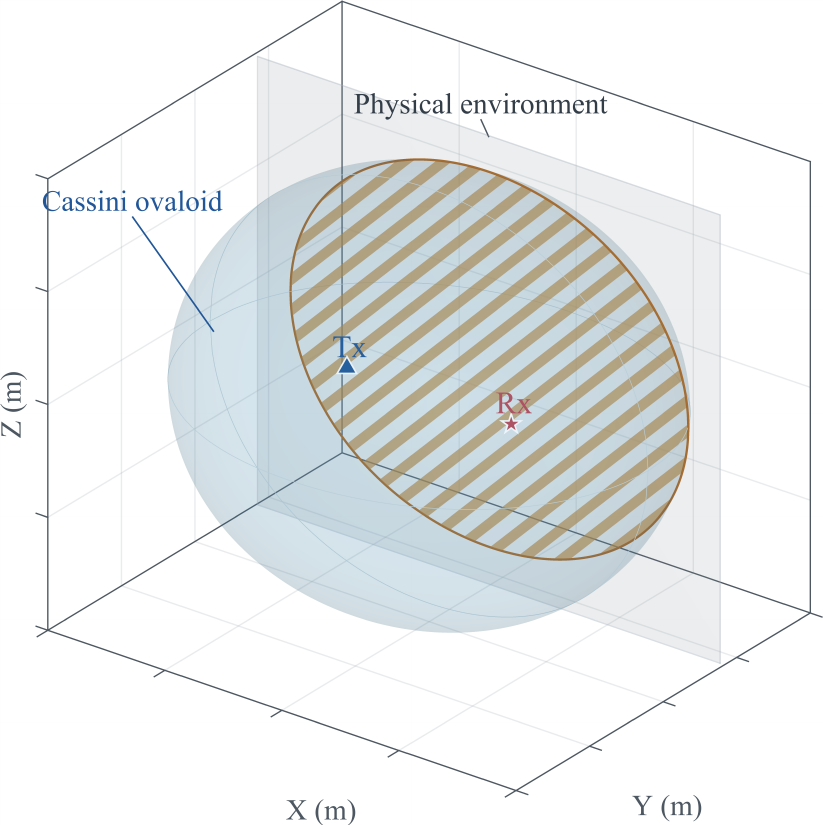}
\caption{Three-dimensional intersection of the Cassini threshold region $\mathcal C_\eta$ (blue) with the physical scattering surface $\Omega$ (gray). The effective scattering region $\mathcal S_{\mathrm{eff}}$ is highlighted in amber. The triangle and star denote Tx and Rx, respectively.}
\label{fig:Cassini_ovaloid}
\end{figure}

The location $\mathbf r_{\mathrm{peak}}$ identifies the strongest scattering contribution but does not specify the spatial extent of the region that contributes significantly to the NLoS received power. We therefore introduce a normalized dynamic-range threshold $\eta\in(0,1)$ and define the effective scattering region as
\begin{equation}
\begin{aligned}
\mathcal{S}_{eff} = \left\{\mathbf{r}'\in\Omega\mid \frac{I(\mathbf{r}';\mathbf{r}_{tx},\mathbf{r}_{rx})}{I_{\max}} \ge \eta 
\right\}
\end{aligned}
\label{eq:effective_support}
\end{equation}
where $I_{\max}=I(\mathbf r_{\mathrm{peak}};\mathbf r_{\mathrm{tx}},\mathbf r_{\mathrm{rx}})$ is the maximum power contribution. Thus, $\mathcal S_{\mathrm{eff}}$ contains the scattering locations whose power contributions remain within the prescribed dynamic range relative to the maximum contribution.
To simplify the notation, define $D(\mathbf r') = \left|\mathbf r'-\mathbf r_{\mathrm{tx}}\right|^2 \left|\mathbf r_{\mathrm{rx}}-\mathbf r'\right|^2$. 
Substituting \eqref{eq:full_SPCD} into \eqref{eq:effective_support}, we obtain a range inequality for the effective scattering region: 
\begin{equation}
\frac{f(\mathbf r')}{D(\mathbf r')}
\ge
\eta
\frac{
f\left(\mathbf r_{\mathrm{peak}}\right)
}{
D\left(\mathbf r_{\mathrm{peak}}\right)
}.
\label{eq:boundary}
\end{equation}
For a homogeneous scattering environment, $f(\mathbf r')=f(\mathbf r_{\mathrm{peak}})=f_0$.
Therefore, \eqref{eq:boundary} reduces to
\begin{equation}
\begin{aligned}
D(\mathbf r')
&=
\left\|\mathbf r'-\mathbf r_{\mathrm{tx}}\right\|^2
\left\|\mathbf r_{\mathrm{rx}}-\mathbf r'\right\|^2 \\
&\le
\frac{1}{\eta}
D\left(\mathbf r_{\mathrm{peak}}\right).
\end{aligned}
\label{eq:boundary_final}
\end{equation}
The three-dimensional region satisfying $\|\mathbf r'-\mathbf A\|^2\|\mathbf r'-\mathbf B\|^2\le C$ is enclosed by a Cassini ovaloid \cite{karatas2013cassini,willis2007bistatic}. In this model, $\mathbf A=\mathbf r_{\mathrm{tx}}$, $\mathbf B=\mathbf r_{\mathrm{rx}}$, and $C=D(\mathbf r_{\mathrm{peak}})/\eta$. Let $\mathcal C_\eta$ denote this threshold-defined region. Since scattering occurs only on the physical scattering environment $\Omega$, the effective scattering region is $\mathcal S_{\mathrm{eff}}=\Omega\cap\mathcal C_\eta$. Under the homogeneous-material assumption, $\mathcal S_{\mathrm{eff}}$ is the portion of the physical scattering surface within the Cassini region, as illustrated in Fig.~\ref{fig:Cassini_ovaloid}.
For a given channel snapshot, replacing the fixed scattering region $V$ with the position-dependent effective scattering region $\mathcal S_{\mathrm{eff}}$, the instantaneous spatial correlation is given by
\begin{equation}
\begin{aligned}
R(\mathbf r_1,\mathbf r_2)
&= P_{\mathrm{tx}}\beta
\int_{\mathcal S_{\mathrm{eff}}}
G(\mathbf r_1,\mathbf r')
G^*(\mathbf r_2,\mathbf r') \\
&\quad \times
\left|G\left(\mathbf r',\mathbf r_{\mathrm{tx}}\right)\right|^2
f(\mathbf r') d\mathbf r'.
\end{aligned}
\label{eq:wan_nf_static_corr_seff}
\end{equation}

\subsection{Spatio-Temporal Correlation under mobility}
\label{subsec:drnsek}

Equation~\eqref{eq:wan_nf_static_corr_seff} gives the instantaneous spatial correlation for a channel snapshot. We now restore the time dependence omitted in the preceding derivation. Consider a Tx moving along $\mathbf r_{\mathrm{tx}}(t)$ while the physical scattering environment remains unchanged over the observation interval. Accordingly, the random scattering coefficient $\psi(\mathbf r')$ remains unchanged, whereas the incident field varies with the instantaneous Tx position:
\begin{equation}
\begin{aligned}
E_{\mathrm{inc}}(\mathbf r',t)&=\sqrt{P_{\mathrm{tx}}}G(\mathbf r',\mathbf r_{\mathrm{tx}}(t)),\\
E(\mathbf r',t)&=E_{\mathrm{inc}}(\mathbf r',t)\psi(\mathbf r').
\end{aligned}
\end{equation}
Using the spatially white assumption in~\eqref{eq:white_micro_response},
the electric field correlation at the scattering locations is given by
\begin{equation}
\begin{aligned}
\mathbb E\!\left[E(\mathbf r'_1,t_1)E^*(\mathbf r'_2,t_2)\right]
&=P_{\mathrm{tx}}G(\mathbf r'_1,\mathbf r_{\mathrm{tx}}(t_1))\\
&\quad\times G^*(\mathbf r'_2,\mathbf r_{\mathrm{tx}}(t_2))
\beta\delta(\mathbf r'_1-\mathbf r'_2).
\end{aligned}
\label{eq:spacetime}
\end{equation}
The spatio-temporal correlation function between the electric fields
at receive antenna locations $\mathbf r_1$ and $\mathbf r_2$
at times $t_1$ and $t_2$, respectively, is defined as
\begin{equation}
R(\mathbf{r}_1,t_1;\mathbf{r}_2,t_2)
=\mathbb{E}\!\left[E(\mathbf{r}_1,t_1)E^*(\mathbf{r}_2,t_2)\right].
\label{eq:spacetime_definition}
\end{equation}

Let $\mathcal S_{\mathrm{eff}}(t)$ denote the effective scattering region corresponding to the Tx position at time $t$.
The spatio-temporal correlation function between receive elements at $\mathbf{r}_1$ and $\mathbf{r}_2$ and times $t_1$ and $t_2$, respectively, is then given by: 
\begingroup
\begin{equation}
\begin{aligned}
& R(\mathbf{r}_1,t_1;\mathbf{r}_2,t_2) = \mathbb{E}\Bigg[
\int_{\mathcal{S}_{eff}(t_1)}\int_{\mathcal{S}_{eff}(t_2)}\quad G(\mathbf{r}_1,\mathbf{r}'_1)G^*(\mathbf{r}_2,\mathbf{r}'_2) \\ 
& \times \bigl(k^2(\mathbf{r}'_1)-k_0^2\bigr)  \bigl(k^2(\mathbf{r}'_2)-k_0^2\bigr) E(\mathbf{r}'_1,t_1)E^*(\mathbf{r}'_2,t_2) \,d\mathbf{r}'_1\,d\mathbf{r}'_2 \Bigg].
\end{aligned}
\label{eq:general_spacetime_double}
\end{equation}
\endgroup

Substituting \eqref{eq:spacetime} into the double integral, the Dirac delta enforces $\mathbf r'_1=\mathbf r'_2$. Consequently, only locations belonging to both $\mathcal S_{\mathrm{eff}}(t_1)$ and $\mathcal S_{\mathrm{eff}}(t_2)$ contribute, and the integration domain reduces to their intersection. The spatio-temporal correlation is then
\begingroup
\begin{equation}
\begin{aligned}
&R(\mathbf{r}_1,t_1;\mathbf{r}_2,t_2) \\
&= P_{tx}\beta \int_{\mathcal{S}_{eff}(t_1)\cap \mathcal{S}_{eff}(t_2)} G(\mathbf{r}_1,\mathbf{r}')G^*(\mathbf{r}_2,\mathbf{r}')\\
&\qquad \times G(\mathbf{r}',\mathbf{r}_{tx}(t_1)) G^*(\mathbf{r}',\mathbf{r}_{tx}(t_2)) f(\mathbf{r}')\,d\mathbf{r}'.
\end{aligned}
\label{eq:drnsek_green}
\end{equation}
\endgroup
Then,  substituting the free space Green's function into \eqref{eq:drnsek_green},  we obtain:
\begingroup
\begin{equation}
\begin{aligned}
&R(\mathbf{r}_1,t_1;\mathbf{r}_2,t_2) \\
&= P_{tx}\beta \int_{\mathcal{S}_{eff}(t_1)\cap \mathcal{S}_{eff}(t_2)}\left( \frac{ e^{-jk_0(\|\mathbf{r}_1-\mathbf{r}'\|-\|\mathbf{r}_2-\mathbf{r}'\|)} }{ 16\pi^2\|\mathbf{r}_1-\mathbf{r}'\|\,\|\mathbf{r}_2-\mathbf{r}'\|} \right)\\
&\qquad \times \left( \frac{ e^{-jk_0(\|\mathbf{r}'-\mathbf{r}_{tx}(t_1)\|-\|\mathbf{r}'-\mathbf{r}_{tx}(t_2)\|)} }{ 16\pi^2\|\mathbf{r}'-\mathbf{r}_{tx}(t_1)\|\,\|\mathbf{r}'-\mathbf{r}_{tx}(t_2)\|}
\right) f(\mathbf{r}')\,d\mathbf{r}'.
\end{aligned}
\label{eq:drnsek_explicit}
\end{equation}
\endgroup
Equation~\eqref{eq:drnsek_explicit} shows that Tx mobility affects the spatio-temporal correlation through the changing Tx-to-scatterer propagation terms and the overlap $\mathcal S_{\mathrm{eff}}(t_1)\cap\mathcal S_{\mathrm{eff}}(t_2)$. Thus, channel non-stationarity arises from changing propagation geometry and effective support, even though the physical scattering environment remains unchanged.

\section{Numerical Validation}
\label{sec:validation}
\input{figures/eta_threshold_macros.tex}

\subsection{RT Setup and Effective Scattering Region Analysis}

\begin{figure}[!t]
\centering
\includegraphics[width=0.8\linewidth]{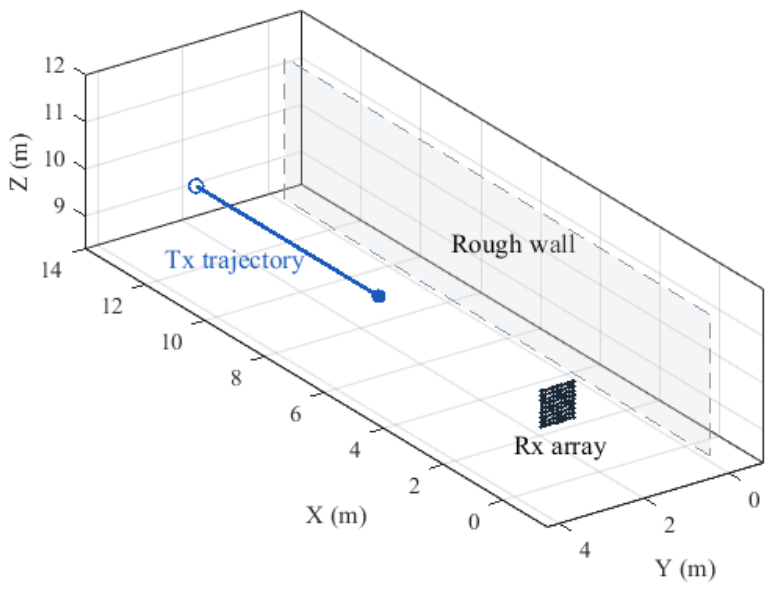}
\caption{Illustration of the RT validation scenario. The receive array lies in the $y$--$z$ plane with its normal along $x$. The transmitter moves along $x$, and only a portion of the rough scattering wall is shown.}
\label{fig:rt_setup}
\end{figure}

\begin{figure*}[!t]
\centering
\includegraphics[width=0.8\textwidth]{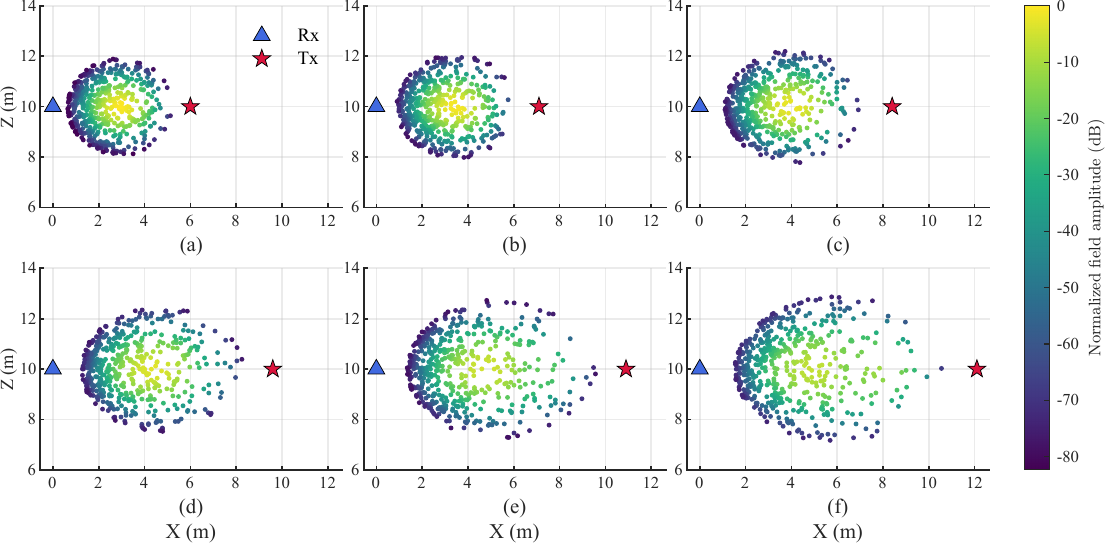}
\caption{Representative Sionna RT scattering-point distributions at Tx snapshot indices $q\in\{1,10,20,30,40,50\}$. The distributions illustrate the displacement and change in spatial extent of the dominant scattering contributions as the Tx moves.}
\label{fig:sionna_snapshots}
\end{figure*}

Although the proposed model is statistical, its spatial and temporal correlation functions can be compared with corresponding second-order statistics derived from RT results. Sionna RT \cite{sionna} provides discrete propagation paths and complex field contributions from which these correlation characteristics can be obtained. Because RT represents propagation through discrete rays, a high ray density is needed to characterize continuous spatial variation in the scattering field, which increases computational cost. We therefore consider a controlled single-wall scenario to examine the spatial distribution and evolution of the scattering region under Tx mobility. The formulation can be extended to multiple scattering surfaces. The validation geometry is shown in Fig.~\ref{fig:rt_setup}.
Simulations are conducted at a carrier frequency of $10$~GHz.
The center of the $101\times101$ receive array is fixed at $(0,3,10)$~m, while the transmitter moves along the $x$-axis from $(6.0,3,10)$~m to $(12.125,3,10)$~m at a velocity of $12.5$~m/s.
The array element spacing is $0.25$ wavelength, and the center array element is used as the reference receive location for determining the effective scattering region.
A rough-surfaced wall is parallel to the $x$--$z$ plane at $y=0.1$~m.
The trajectory is uniformly sampled at $50$ positions, with a snapshot displacement of $0.125$~m.

At each transmitter snapshot, the scattering points associated with the $500$ strongest received-power contributions are retained for visualization.
Fig.~\ref{fig:sionna_snapshots} shows representative scattering-point distributions from the RT results at snapshot indices $q\in\{1,10,20,30,40,50\}$, where $q$ indexes the uniformly sampled Tx positions along its trajectory. The blue triangle and red star denote the Rx and Tx positions, respectively, and the colored markers represent ray-traced scattering points. As the Tx moves along the $x$-axis, the dominant scattering contributions shift along the wall, while their spatial extent also varies with the Tx position. This evolution demonstrates the position-dependent variation of the effective scattering region characterized by the proposed model.

It should be noted that the RT results consist of a finite set of discrete propagation paths and associated scattering points, whereas the proposed model describes scattering through a continuous surface integral.
In constructing the RT correlation functions used in the subsequent comparisons, the contributions associated with distinct scattering points are assumed to be statistically independent.
Therefore, a pointwise correspondence between individual ray-traced scattering points and the continuous model is not expected.
Instead, Fig.~\ref{fig:sionna_snapshots} provides a qualitative RT reference for the principal behavior considered in the proposed formulation, namely the displacement and deformation of the effective scattering region under transmitter mobility.

\subsection{Validation of Spatial and Temporal Correlations}

For the following comparisons, we provisionally set $\eta=0.1$. Its selection is discussed after the spatial and temporal validation.
The spatial correlation is examined by setting the two time instants to the same transmitter snapshot and varying the receive-element position.
The temporal correlation is examined by fixing the receive-element position and varying the transmitter snapshot relative to a selected reference snapshot.
These comparisons evaluate whether the proposed model captures the spatial correlation over the receive element and its temporal evolution along the transmitter trajectory.

\subsubsection{Scattering-Field Distribution Similarity}

Let $P_q^{(\mathrm{RT})}$, $P_q^{(\mathrm{prop})}$, and $P_q^{(\mathrm{fix})}$ denote the normalized scattering distributions at snapshot $q$ for RT, the proposed model, and the fixed-region model, respectively. We use Jensen-Shannon divergence because it is symmetric and finite for distributions with non-overlapping support, making it suitable for comparing normalized scattering distributions.
The fixed scattering region model retains the effective scattering region and its normalized distribution obtained at $q=1$, i.e., $P_q^{(\mathrm{fix})}=P_1^{(\mathrm{prop})}$.
For $x\in\{\mathrm{prop},\mathrm{fix}\}$, the Jensen-Shannon
divergence relative to RT is defined as
\begin{align}
M_q^{(x)}
&=
\frac{1}{2}
\left(
P_q^{(\mathrm{RT})}+P_q^{(x)}
\right),\\
D_{\mathrm{JS}}^{(x)}(q)
&=
\frac{1}{2}
D_{\mathrm{KL}}\left(
P_q^{(\mathrm{RT})}\middle\|M_q^{(x)}
\right)
\nonumber\\
&\quad+
\frac{1}{2}
D_{\mathrm{KL}}\left(
P_q^{(x)}\middle\|M_q^{(x)}
\right),
\label{eq:js_divergence}
\end{align}
where $D_{\mathrm{KL}}(\cdot\|\cdot)$ denotes the Kullback-Leibler
divergence. The normalized Jensen-Shannon similarity is
\begin{equation}
S_{\mathrm{JS}}^{(x)}(q)
=
1-
\frac{D_{\mathrm{JS}}^{(x)}(q)}{\ln 2},
\qquad
0\leq S_{\mathrm{JS}}^{(x)}(q)\leq 1.
\label{eq:js_similarity}
\end{equation}
A value close to unity indicates that the corresponding model
distribution closely agrees with the RT distribution.

\begin{figure}[!t]
\centering
\includegraphics[width=\linewidth]{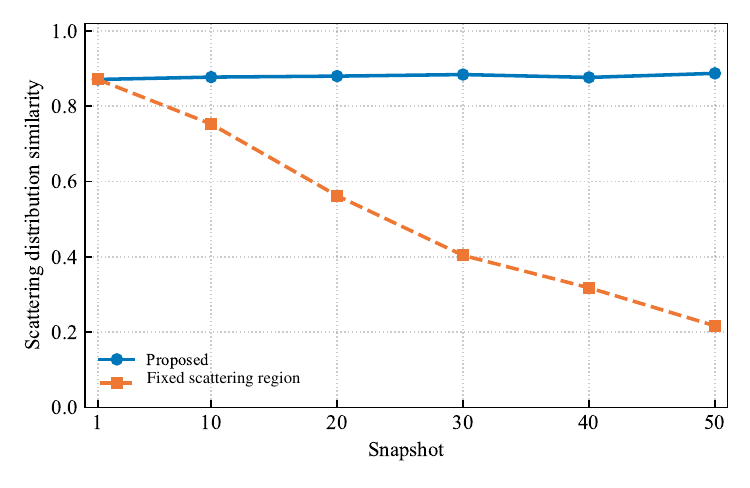}
\caption{Normalized Jensen-Shannon similarity of the proposed model and the fixed scattering region model relative to RT at representative snapshots.}
\label{fig:scattering_distribution_similarity}
\end{figure}

As shown in Fig.~\ref{fig:scattering_distribution_similarity}, the two models have the same distribution at $q=1$ and therefore yield the same similarity of $0.871$ relative to RT. As the transmitter moves, the similarity between the proposed model and RT remains between $0.871$ and $0.887$. In contrast, the similarity between the fixed scattering region model and RT decreases from $0.871$ at $q=1$ to $0.217$ at $q=50$.
These results indicate that a fixed scattering region cannot capture the displacement and deformation of the RT scattering-field distribution along the transmitter trajectory. Updating the effective scattering region enables the proposed model to maintain consistent agreement with RT.

\subsubsection{Spatial Correlation}

\begin{figure*}[!t]
\centering
\includegraphics[width=0.9\textwidth]{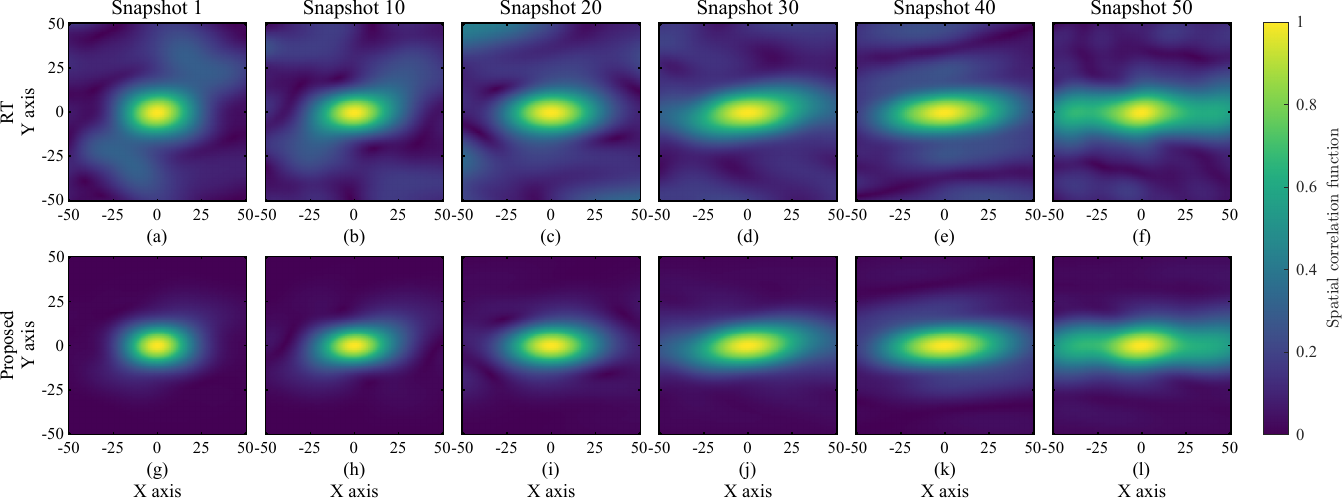}
\caption{Comparison of the normalized spatial correlation maps obtained from RT and the proposed model at representative transmitter snapshots $q\in\{1,10,20,30,40,50\}$. The top and bottom rows correspond to the RT results and the proposed model, respectively.}
\label{fig:rt_time_slice}
\end{figure*}

By setting $t_{1}=t_{2}=t_{q}$, the spatio-temporal correlation function in~\eqref{eq:drnsek_explicit} reduces to the spatial correlation function at snapshot $q$.
We evaluate the spatial correlation between the reference receive element at $\mathbf r_0$ and each receive element $\mathbf r_n$ in the planar array. Fig.~\ref{fig:rt_time_slice} compares the spatial correlation values from RT and the proposed model at six representative Tx snapshots, $q\in\{1,10,20,30,40,50\}$. At the initial snapshots, correlation values are largest near the reference receive element.
As the transmitter moves, the region with larger spatial-correlation values in the RT results expands along the horizontal array dimension while remaining more localized in the orthogonal direction.
The proposed model captures this evolution across the considered snapshots.
This behavior is associated with the variation of the effective scattering region along the transmitter trajectory.

The proposed model captures the location, orientation, and spatial range of the dominant spatial correlation region at the considered snapshots.
The remaining discrepancies are mainly confined to low-correlation areas outside this region, where the RT results fluctuate because of the finite set of discrete specular and diffuse paths.
In contrast, the proposed model is formulated as a continuous surface integral and therefore produces smoother spatial correlation distributions.
These local discrepancies have a limited influence on the dominant spatial correlation structure.
Overall, the results demonstrate that the proposed model captures the spatial correlation evolution induced by transmitter mobility.

\subsubsection{Temporal Correlation}

\begin{figure}[!t]
\centering
\includegraphics[
    width=\linewidth,
    height=0.6\textheight,
    keepaspectratio
]{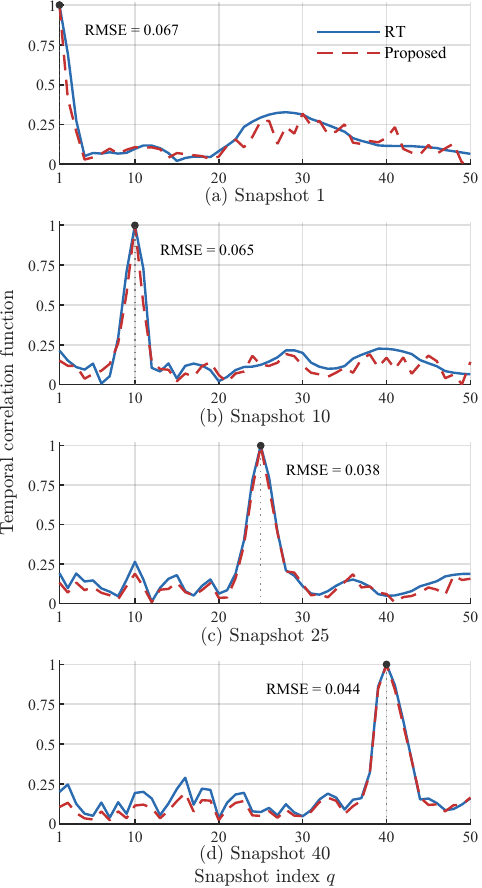}
\caption{Temporal correlation for reference transmitter snapshots
$q_0=1$, $10$, $25$, and $40$.}
\label{fig:rt_temporal}
\end{figure}

By fixing $\mathbf r_1=\mathbf r_2=\mathbf r_0$, the temporal correlation is evaluated between each Tx snapshot $q$ and a reference snapshot $q_0$. Fig.~\ref{fig:rt_temporal} compares the normalized temporal correlations obtained from RT and the proposed model for $q_0\in\{1,10,25,40\}$. For each reference snapshot, the correlation reaches its maximum at $q=q_0$ and generally decreases as the Tx moves away from the reference position. According to~\eqref{eq:drnsek_explicit}, this decorrelation results from both the variation of the Tx-to-scatterer propagation phases and the changing overlap $\mathcal S_{\mathrm{eff}}(t_q)\cap\mathcal S_{\mathrm{eff}}(t_{q_0})$.

The correlation profiles differ across the four reference snapshots, even for the same snapshot separation $|q-q_0|$. This indicates that the temporal correlation depends on the specific pair of Tx positions rather than only on their separation, demonstrating temporal non-stationarity induced by Tx mobility. The proposed model reproduces the main correlation peaks and decay trends observed in RT, with remaining discrepancies mainly in low-correlation regions due to the discrete path structure of RT.

\subsection{Threshold Sensitivity and Selection}

\begin{figure}[!t]
\centering
\includegraphics[width=0.8\linewidth]{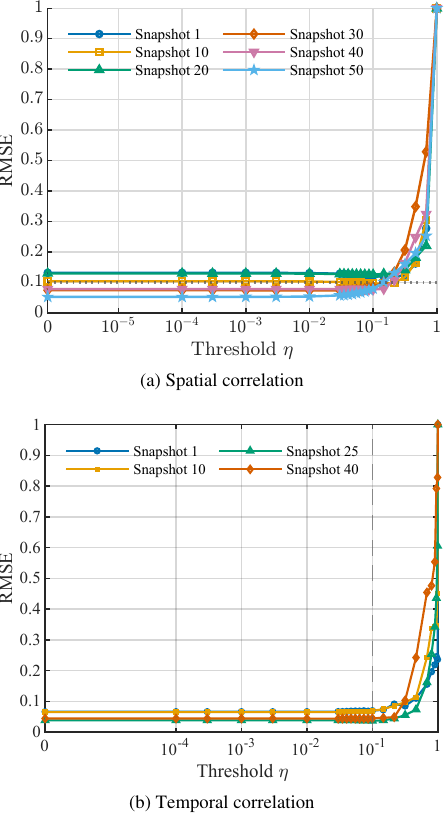}
\caption{Threshold sensitivity of correlation errors. (a) Original spatial RMSE scan. (b) Added temporal RMSE scan with the original fitted window weights held fixed. The dashed vertical line in (b) indicates $\eta=0.1$. Both panels use the empty-support display convention at $\eta=1$, where the endpoint is assigned a unit value rather than computed from normalized RMSE.}
\label{fig:eta_sensitivity}
\end{figure}

After the spatial and temporal comparisons, we assess threshold sensitivity. Fig.~\ref{fig:eta_sensitivity}(a) retains the original spatial scan. Panel (b) adds a temporal scan with the original fitted scattering-window weights held fixed throughout, without fitting them again for different thresholds. The additional threshold masks are determined from normalized local power contributions at each snapshot, and their intersection is used to calculate the correlation between two snapshots.

At the $q$th transmitter snapshot $t_q$, let $\mathbf r_0$ denote the position of the reference receive element and $\mathbf r_n$ the position of the $n$th receive element. The correlation functions between these two elements, generated by the proposed model and obtained from RT results, are denoted by
\begin{align}
R_{q,n}^{\mathrm{prop}}(\eta)
&\triangleq
R^{\mathrm{prop}}
\left(\mathbf{r}_0,t_q;\mathbf{r}_n,t_q;\eta\right),
\label{eq:prop_correlation_sample}\\
R_{q,n}^{\mathrm{RT}}
&\triangleq R^{\mathrm{RT}}\left(\mathbf{r}_0,t_q;\mathbf{r}_n,t_q
\right).\label{eq:rt_correlation_sample}
\end{align}

Under the assumption that contributions from distinct ray-traced scattering points are statistically independent, $R_{q,n}^{\mathrm{RT}}$ is obtained by summing their individual correlation contributions.
The root-mean-square error (RMSE) at the $q$th snapshot is given by
\begin{align}
&\mathrm{RMSE}_{q}(\eta)=
\nonumber\\
&\quad
\sqrt{\frac{1}{N_a}\sum_{n=1}^{N_a}
\left(
\frac{\left|R_{q,n}^{\mathrm{prop}}(\eta)\right|}
{\displaystyle\max_{1\leq m\leq N_a}\left|R_{q,m}^{\mathrm{prop}}(\eta)\right|
}- \frac{ \left|R_{q,n}^{\mathrm{RT}}\right|
}{\displaystyle\max_{1\leq m\leq N_a}
\left|R_{q,m}^{\mathrm{RT}}\right|
}\right)^2},
\label{eq:threshold_rmse}
\end{align}
where $N_{\mathrm{a}}$ denotes the number of receive antenna elements. Each correlation vector is normalized by its maximum magnitude before the RMSE is computed.

For the added temporal scan, let $c_{q_0}^{\mathrm{prop}}(q;\eta)$ denote the magnitude of the correlation between snapshots $q_0$ and $q$, normalized by the geometric mean of their individual powers. The corresponding RT reference is $c_{q_0}^{\mathrm{RT}}(q)$. With $Q=50$, the temporal error is
\begin{equation}
\mathrm{RMSE}_{\mathrm T,q_0}(\eta)
=\sqrt{\frac{1}{Q}\sum_{q=1}^{Q}
\left[c_{q_0}^{\mathrm{prop}}(q;\eta)-c_{q_0}^{\mathrm{RT}}(q)\right]^2}.
\label{eq:temporal_threshold_rmse}
\end{equation}
The untruncated case $\eta=0$ reproduces the original temporal curves in Fig.~\ref{fig:rt_temporal}. Applying the additional masks at $\eta=0.1$ gives a small change, so panel (b) is a sensitivity extension of the original window rather than an exact reproduction of Fig.~\ref{fig:rt_temporal} at that threshold. The original temporal figure is retained.

The original spatial scan supports retaining $\eta=0.1$ before larger thresholds substantially increase error. In the added temporal scan, pooling squared errors over the four reference snapshots gives RMSE $0.0571$ at $\eta=0.1$, compared with $0.0551$ for the untruncated window. Thus, $0.1$ remains a reasonable operating value in the low-sensitivity range, without being claimed as the error-minimizing threshold.

At the limiting endpoint $\eta=1$, we use an empty scattering region and assign a unit error for display, consistently with the original spatial plot. The normalized correlation of a zero-power region is undefined, so this assigned endpoint is excluded from quantitative threshold selection.

\subsection{Discussion}
\label{subsec:numerical_discussion}

The deterministic incident field and dynamic-range threshold are modeling tools. The first represents the spatially nonuniform field arriving at the scattering locations, while the second identifies the effective scattering region for each propagation geometry. They do not cause physical channel non-stationarity. Rather, transmitter motion changes the propagation geometry and the effective scattering region, so the spatial and temporal correlations vary even when the physical wall and the statistics of the random scattering response remain unchanged.

The present evaluation considers a single large rough wall with approximately homogeneous material properties.
This configuration isolates the effects of the spatially varying incident field, cascaded propagation loss, and dynamic-range threshold.
In more complex environments involving multiple interacting surfaces, material discontinuities, or blockage transitions, the effective scattering region may be separated into multiple parts or change abruptly.
Future work will extend the proposed formulation to such scenarios by incorporating material-dependent scattering responses and scattering contributions from multiple surfaces.

\section{Conclusion}
\label{sec:conclusion}

This paper developed a non-stationary near-field channel model for EIT using electromagnetic scattering theory. The field at each scattering location is decomposed into a deterministic incident field and a spatially white random scattering response. The local power contribution density and a normalized dynamic-range threshold determine the position-dependent effective scattering region. Under a homogeneous-material assumption, its boundary is characterized by the intersection of a Cassini ovaloid with the physical scattering surface. Incorporating this time-varying region into the spatio-temporal correlation function characterizes correlation changes under transmitter mobility. Comparisons with Sionna RT show that the model captures the main changes in spatial and temporal channel correlations.

\bibliographystyle{IEEEtran}
\bibliography{refs_v4}

\end{document}

%% file: figures/eta_threshold_macros.tex
\newcommand{\EtaRecommended}{0.1}
\newcommand{\EtaRecommendedDb}{-10.000}
\newcommand{\EtaSixMeanSimilarityPercent}{90.226}
\newcommand{\EtaAllMeanSimilarityPercent}{90.942}
\newcommand{\EtaZeroSixMeanRmse}{0.095073}
\newcommand{\EtaZeroAllMeanRmse}{0.088144}
\newcommand{\EtaNextTested}{0.1468}
\newcommand{\EtaNextSixMeanRmse}{0.104040}
\newcommand{\EtaNextAllMeanRmse}{0.096260}
\newcommand{\EtaOneSixMeanRmse}{1.000000}
\newcommand{\EtaOneAllMeanRmse}{1.000000}